\documentclass[a4paper,11pt]{article}
\usepackage{jinstpub}
\usepackage{float}
\usepackage{lineno}

\title{A GPSDO-Referenced Direct Digital Synthesizer Clock near 65536 Hz for Laboratory Data Acquisition Systems}
\author{S.~Ballmer,${^a}$ D.~A.~Brown,${^a}$ C.~Cahillane,${^a}$ S.~Goswami,${^a}$ A.~R.~Podviianiuk,${^b}$ R.~B.~Podviianiuk,${^a}$${^,}$${^1}$ J.~A.~Rodriguez ${^a}$${^,}$${^1}$
}
\affiliation{${^a}$Syracuse University,\\
140 Sims Drive, Syracuse, NY 13244, U.S.A.}
\affiliation{${^b}$Institute for Nuclear Research of the National Academy of Sciences of Ukraine,\\
47 Nauky Avenue, Kyiv 03028, Ukraine}

\emailAdd{rpodviia@syr.edu, jrodr159@syr.edu}

\date{July 2026}

\abstract{We present a direct digital synthesis (DDS) clock source near 65536~Hz for laboratory data acquisition systems that run at power-of-two sample rates, such as test stands of the LIGO Control and Data System (CDS). The synthesizer derives a 200~MHz system clock from the 10~MHz output of a GPS-disciplined oscillator (GPSDO), programs an AD9959 DDS with a fixed frequency tuning word (FTW), and converts the DDS sine wave into four TTL outputs. Because the 32-bit FTW must be an integer, the output frequency is $f_{\mathrm{FTW}}=65536.005422473$~Hz, a fractional offset of $8.3\times10^{-8}$ from $2^{16}$~Hz. Relative to an ideal 65536~Hz clock, the output gains one cycle every 184~s, and its edges are not aligned to the GPS one-pulse-per-second (1~PPS) signal. The synthesizer therefore suits CDS systems that need a stable binary-rate clock but not GPS-synchronous sampling; it does not meet the timing requirements of a GPS-synchronized detector data acquisition system. We characterized the output over more than 500 hours of continuous operation with a CNT-91 counter referenced to a separate GPSDO, at gate times of 10, 100, and 1000~s, and cross-checked the frequency with a purpose-built reciprocal counter. The CNT-91 mean frequencies agree with $f_{\mathrm{FTW}}$ within 1.5 standard errors at every gate time, with fractional offsets below $10^{-12}$. Linear regression finds no significant drift; for a 287-hour run at a 1000~s gate time, the fitted drift rate is $(2.92\pm8.10)\times10^{-14}$~Hz/s. For averaging times of 100--1000~s, the overlapping Allan deviation of the measured system falls with a log-log slope between those of white frequency and white phase modulation; a direct comparison of the two GPSDOs reproduces it, so the measured stability there is set by the references. With the synthesizer and counter on a common reference, the added instability is $3.3\times10^{-11}$ at 10~s and $1.1\times10^{-12}$ at 9180~s, a factor of 2--6 below that of the reference pair. No drift signature appears within the statistically reliable range.

\keywords{Detector control systems; Analogue electronic circuits; Digital electronic circuits; Digital signal processing; Modular electronics; Data analysis; Analysis and statistical methods}

}

\begin{document}

\footnotetext[1]{Corresponding author.}

\maketitle

\section{Introduction}

Advances in computing and microelectronics have transformed electronic instrumentation. Digital systems have replaced dedicated analog solutions in many applications, from consumer and industrial electronics to scientific instruments for space science~\cite{Nagasawa2026}, gravitational-wave detection~\cite{Bork2020}, dark matter searches~\cite{XENONnT_DAQ2022}, and high-energy physics~\cite{ATLAS2025}. Their advantages include predictable and controllable parameters, software-defined operation, reproducibility, and, in many cases, reduced sensitivity to environmental variations.

Modern data acquisition systems use digitizers to convert analog signals from physical processes into digital form, which allows different analyses to be applied to the same dataset. Such systems require precise clock references. In some applications the clock must also be synchronized to an external time standard, often a GPS-based timing reference, as in searches for exotic physics with globally distributed sensor networks~\cite{GNOME2019}, dark matter direct-detection experiments~\cite{XENONnT_DAQ2022}, and gravitational-wave detectors~\cite{Bartos2010}.

Commercial digitizers commonly use decimal sampling rates, such as multiples of powers of ten, which suit general-purpose instrumentation. Some scientific control and data acquisition systems, however, require binary frequency relationships. For example, LIGO Control and Data System (CDS) real-time tasks run synchronously at $2^n$ rates from 2048~Hz to 65536~Hz~\cite{Bork2012}. Power-of-two clock frequencies simplify digital signal processing and timing coordination within such binary architectures.

Although CDS~\cite{Bork2020} was developed for gravitational-wave detectors, its architecture also serves other experiments. At Syracuse University, CDS systems run or are planned in laboratories for high-power laser systems and optical metrology, and in the Digital Controls Lab, which is developing a White Rabbit timing distribution system to synchronize CDS systems between laboratories. Each CDS installation needs a stable reference clock at a binary rate to provide the time base for data acquisition, digital signal processing, and control.

In this work, we present a synthesizer based on direct digital synthesis (DDS), referenced to the 10~MHz output of a GPS-disciplined oscillator (GPSDO), that clocks binary-rate data acquisition systems near 65536~Hz, tested here as the clock of a LIGO CDS test stand, and we characterize its output frequency, stability, and drift over more than 500 hours. This work is a first step in a timing development program for next-generation gravitational-wave detectors, whose data acquisition systems are synchronized to GPS time~\cite{Bartos2010}. We take the requirement for such a system to be a clock whose long-term mean frequency is exactly $2^{16}$~Hz and whose sample edges are aligned to the GPS one-pulse-per-second (1~PPS) signal, so that the system neither gains nor loses a sample over years of operation. The synthesizer described here uses a fixed frequency tuning word (FTW) and does not meet that requirement: its output is offset from $2^{16}$~Hz by 5.42~mHz and is not phase-aligned to the 1~PPS. It is intended for laboratory and test-stand systems in which a stable binary-rate clock suffices. A second objective is to characterize the stability of the DDS itself, as a basis for the exact, PPS-aligned version that Section~\ref{sec:conclusions} discusses.

\section{Synthesizer: Principle of Operation}

\begin{figure}[htbp]
   \centering
   \includegraphics[width=0.9\linewidth]
    {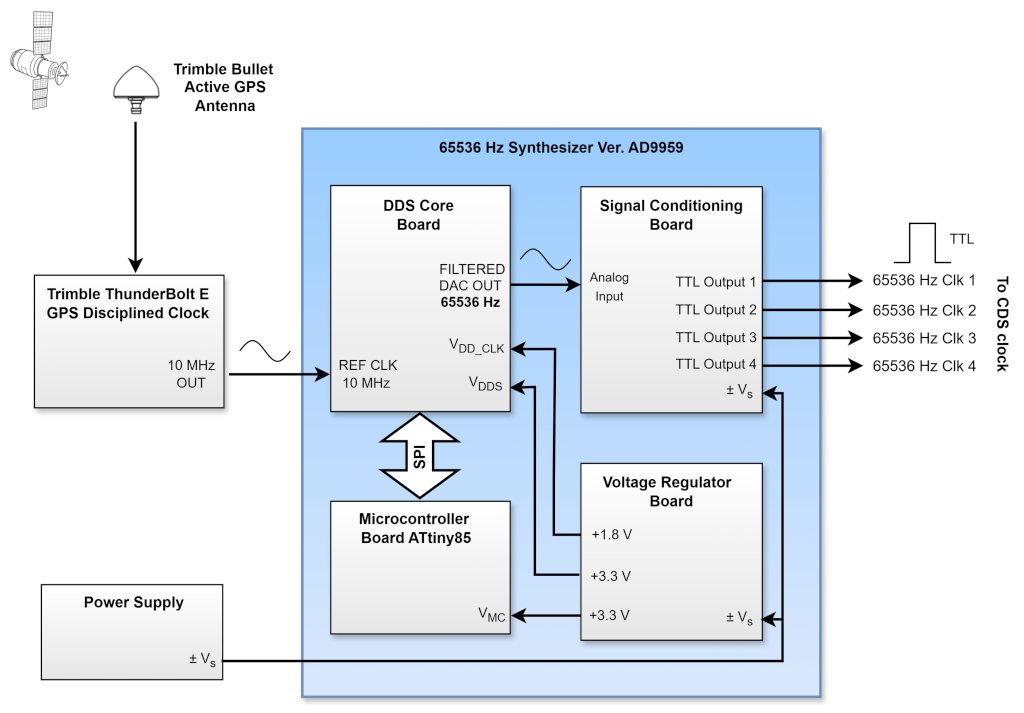}
   \caption{Block diagram of the synthesizer. A Trimble ThunderBolt~E GPSDO supplies the 10~MHz reference. The AD9959 DDS, programmed over a serial peripheral interface (SPI) by an ATtiny85 microcontroller, multiplies the reference to a 200~MHz system clock and synthesizes a sine wave near 65536~Hz, which the signal-conditioning electronics convert into four TTL outputs.}
   \label{fig:fig_Synthesizer_Block_Diagram}
\end{figure}

The synthesizer architecture consists of external and internal functional stages, illustrated in Figure~\ref{fig:fig_Synthesizer_Block_Diagram}. The external stage includes a 10~MHz GPSDO and a power supply unit. The internal stages include a DDS core, a microcontroller that configures and programs the DDS, a voltage regulator board that supplies the internal boards, and signal-conditioning electronics that convert the DDS's sinusoidal output into transistor-transistor logic (TTL) clock signals for the CDS clock inputs. The following subsections describe each stage.

\subsection{GPS-Disciplined Oscillator}

The synthesizer uses a GPSDO reference that provides a 1~PPS signal and a 10~MHz sine wave, both synchronized to GPS time. The reference is a Trimble ThunderBolt~E GPS disciplined clock~\cite{TrimbleThunderboltE}, built around an oven-controlled crystal oscillator and connected to a Trimble Bullet active antenna. According to the manufacturer's specifications, the unit provides 1~PPS timing accuracy of 15~ns (one sigma), 10~MHz frequency accuracy of $1.16 \times 10^{-12}$ over a one-day averaging period, and phase noise of $-145$~dBc/Hz at 10~kHz and 100~kHz offsets. Its 10~MHz sine wave, with a measured amplitude of 2.6~V peak-to-peak, drives the DDS.

\subsection{DDS Core and Microcontroller}

Direct digital synthesis~\cite{Murphy2004} generates a programmable frequency from a stable reference clock by digital phase accumulation followed by digital-to-analog conversion~\cite{Nicholas1991,Adad2012}. The central component of the synthesizer is the AD9959 DDS~\cite{AD9959}, which has a 32-bit phase accumulator. Its output frequency is set by the FTW and the system clock frequency. The DDS derives its internal system clock from the GPS-disciplined 10~MHz reference. An ATtiny85 microcontroller~\cite{ATtiny85_Microchip} configures the DDS over SPI. During initialization, the microcontroller sets the internal phase-locked loop of the DDS to multiply the 10~MHz reference by its maximum integer factor ($\times$20), giving a 200~MHz system clock $f_{\mathrm{clk}}$, the highest value that can be reached from the 10~MHz reference. The microcontroller then writes the FTW to the Channel Frequency Tuning Word register (CFTW0, address 0x04). The output frequency for a given FTW is
\begin{equation}
f_{\mathrm{out}}=\frac{\mathrm{FTW}\times f_{\mathrm{clk}}}{2^{32}}.
\label{eq:eq_DDS_Fout}
\end{equation}

Because the FTW is an integer, the DDS cannot in general produce a desired frequency exactly. For a target frequency of 65536~Hz and $f_{\mathrm{clk}}=200$~MHz, the exact tuning word is 1407374.88355328, and the two nearest integers are 1407374 and 1407375. Table~\ref{tab:dds_configurations} lists the resulting output frequencies, frequency offsets, timing offset rates, and phase rates. The timing offset rate and phase rate express the same frequency offset in the time and phase domains: the timing offset rate is the fractional frequency offset, and the phase rate is the absolute frequency offset multiplied by 360$^\circ$. These quantities are fixed consequences of the FTW quantization and remain constant throughout any measurement. We selected FTW~$=1407375$, which gives the smaller absolute frequency error, and denote the resulting output frequency by $f_{\mathrm{FTW}}=65536.005422473$~Hz.

The offset has direct consequences for timing. Relative to an ideal 65536~Hz clock, the output gains one cycle every 184.4~s (about 468 cycles per day), and its accumulated time error grows by 82.7~ns every second (7.1~ms per day). No integer FTW gives exactly 65536~Hz from any system clock available here: an exact output requires $f_{\mathrm{clk}}$ to divide $2^{48}$, that is, to be a power of two, whereas every integer multiple of the 10~MHz reference contains the factor $5^7$. Because the offset accumulates as a timing error, the synthesizer suits applications in which data are not stored with absolute timestamps, such as clocking laboratory servo loops for feedback control.

\begin{table}[h]
\caption{Comparison of the two DDS configurations nearest to a 65536~Hz output at $f_{\mathrm{clk}}=200$~MHz. The timing offset rate is the fractional frequency offset expressed in ns/s; the phase rate is the frequency offset expressed in degrees of output phase per second. Both reflect the fixed, theoretical consequence of the phase accumulator's finite resolution for a given FTW, and are distinct from the experimentally measured frequency drift reported elsewhere in this work.}
\label{tab:dds_configurations}
\centering
\begin{tabular}{ccccc}
\hline
FTW & Output Frequency & Frequency Offset & Timing Offset Rate  & Phase Rate\\
&(Hz) & (mHz) & (ns/s) & ($^\circ$/s)\\
\hline
1407374 & 65535.958856344 & $-41.14$ & $-627.8$ & $-14.81$ \\
1407375 & 65536.005422473 & $+5.42$ & $+82.7$ & $+1.95$ \\
\hline
\end{tabular}
\end{table}

Other system clock frequencies available from the 10~MHz reference do not remove the offset. Several (for example, 180~MHz) give the same 5.42~mHz offset as 200~MHz, and some give smaller offsets, such as $-1.56$~mHz at 70~MHz. Because no available system clock eliminates the offset, we selected 200~MHz, the maximum available, which gives the shortest DAC update interval (5~ns, compared with 14.3~ns at 70~MHz) and hence the finest temporal sampling of the synthesized waveform.

\subsection{Signal Conditioning Electronics}

\begin{figure}[htbp]
   \centering
   \includegraphics[width=0.999\linewidth]
    {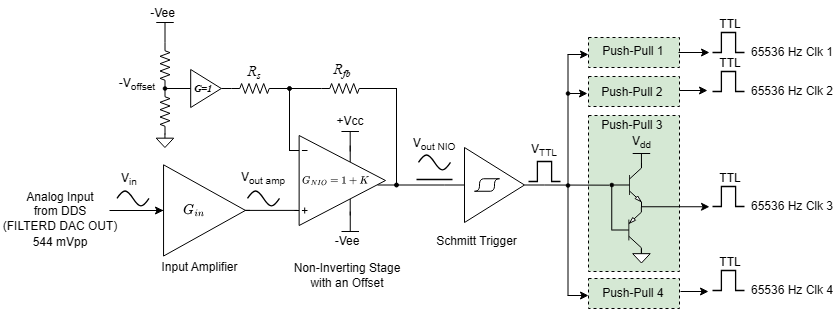}
   \caption{Block diagram of the signal-conditioning electronics. A non-inverting amplifier, a buffered DC bias network, and a non-inverting stage with an offset, powered by $+V_{cc}=+12\,\mathrm{V}$ and $-V_{ee}=-12\,\mathrm{V}$, condition the DDS sine wave $V_{\mathrm{in}}$; a Schmitt trigger converts it to a square wave, and four push-pull stages drive the TTL outputs.}
   \label{fig:fig_Signal_Conditioning_Stage}
\end{figure}

The signal-conditioning electronics interface the DDS output with systems that require a stable digital clock reference signal. They convert the DDS's analog sinusoidal output into a square wave with fast, well-defined edges, using the stages shown in Figure \ref{fig:fig_Signal_Conditioning_Stage}. The analog portion consists of a non-inverting amplifier, a DC bias network (a voltage divider followed by a buffer), and a non-inverting stage with an offset. The digital portion consists of a Schmitt trigger and four push-pull output stages, one per output channel. Although the electronics can be configured for other logic levels, the measurements in this paper use TTL levels, as required by the clock inputs of LIGO CDS systems.

The analog portion of the signal-conditioning electronics adapts the DDS output $V_{\mathrm{in}}$ to the switching thresholds ($V_{T+}$, $V_{T-}$) of the Schmitt trigger. It uses low-noise precision ADA4898 operational amplifiers~\cite{ADA4898}, which have a voltage noise of 0.9--1.1~nV/$\sqrt{\mathrm{Hz}}$ and a distortion of $-93$~dBc at 500~kHz. The DDS signal first passes through a non-inverting amplifier with a gain of $G_{\mathrm{in}} = 2$ (Ref.~\cite{HorowitzHill2015art}, Section~4.2.2). The amplified signal $V_{\mathrm{out\,amp}}$ drives the non-inverting input of a non-inverting stage with an offset (NIO; Figure~\ref{fig:fig_Signal_Conditioning_Stage}), whose gain is
\begin{equation}
    G_{\mathrm{NIO}} = 1 + \dfrac{R_{fb}}{R_s} = 1 + K = 3.2 .
\end{equation} 

A DC bias network applies the voltage $-V_{\mathrm{offset}}$ to the inverting input of the non-inverting stage with an offset. The network consists of a voltage divider supplied by the negative rail $-V_{ee}$ and buffered by a voltage follower, which keeps the offset independent of the loading of subsequent stages. The bias voltage is
\begin{equation}
    -V_{\mathrm{offset}} = -0.09\,V_{ee}.
\end{equation}
The non-inverting stage with an offset (Ref.~\cite{HorowitzHill2015art}, Section~4.2.2) combines its two inputs to give
\begin{equation}
    V_{\mathrm{out\,NIO}} = V_{\mathrm{out\,amp}}\left(1+K\right) + V_{\mathrm{offset}}\,K,
\end{equation}
which drives the Schmitt trigger.

\begin{figure}[!h]
\centering
\includegraphics[width=0.95\textwidth]{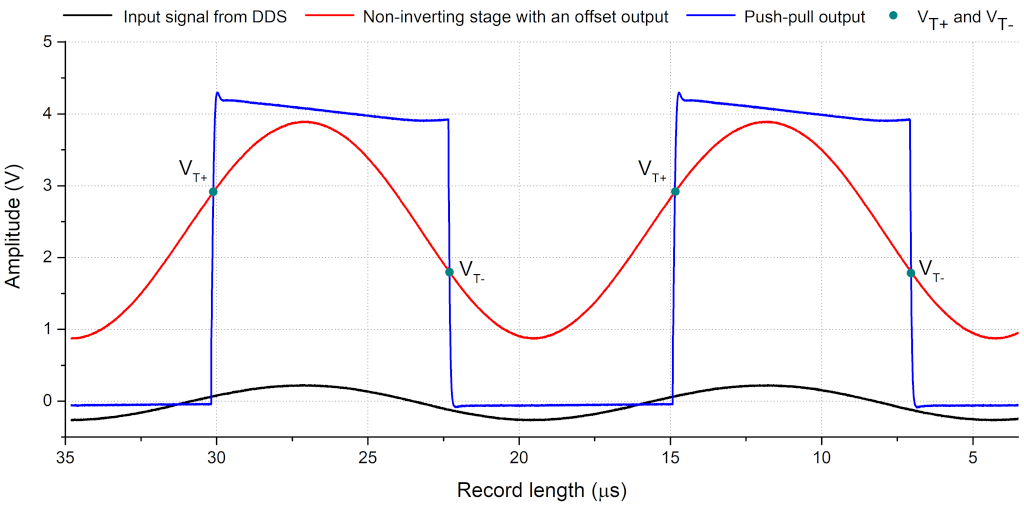}
\caption{Oscilloscope capture of the signal-conditioning electronics: the DDS output $V_{\mathrm{in}}$, the  non-inverting stage with an offset output $V_{\mathrm{out\,NIO}}$, and the TTL output $V_{\mathrm{TTL}}$ of a push-pull stage. The markers $V_{T+}$ and $V_{T-}$ indicate the Schmitt trigger's switching thresholds, measured as the values of $V_{\mathrm{out\,NIO}}$ at the TTL transitions (Table~\ref{tab:hysteresis}).}
\label{fig:signal_conditioning_waveforms}
\end{figure}

The digital portion of the signal-conditioning electronics converts $V_{\mathrm{out\,NIO}}$ into four identical digital signals that can drive low-impedance loads. A Schmitt trigger (SN74LVC1G17~\cite{SN74LVC1G17}), supplied by $V_{dd}=+5$~V, switches high when its input rises through the positive-going threshold $V_{T+}$ and low when its input falls through the negative-going threshold $V_{T-}$. The hysteresis is
\begin{equation}
    \Delta V_T = V_{T+} - V_{T-}.
\label{eq:eq_Schmit_trigger_Hystersesis}
\end{equation}
We measured $V_{T+}$ and $V_{T-}$ from oscilloscope captures (Figure~\ref{fig:signal_conditioning_waveforms}) as the values of $V_{\mathrm{out\,NIO}}$ at the rising and falling edges of the TTL output $V_{\mathrm{TTL}}$. Across six switching cycles the hysteresis ranged from 1.101~V to 1.114~V (Table~\ref{tab:hysteresis}). The measured hysteresis exceeds the datasheet value of 0.985~V at $V_{dd}=5$~V by 11.8--13.1\%. The larger hysteresis is not expected to degrade performance, because a wider hysteresis window improves noise immunity: a larger noise fluctuation is needed to cause a false transition.

\begin{table}[h]
\centering
\caption{Measured hysteresis $ \Delta V_T$ of the SN74LVC1G17 Schmitt trigger,
obtained from $V_{T+}$  and $V_{T-}$  intersection points read directly from the oscillogram.}
\label{tab:hysteresis}
\begin{tabular}{c c c c}
\hline
Case & $V_{T+}$  (V) & $V_{T-}$  (V)&  $ \Delta V_T$ (V) \\
\hline
Minimum Observed & 2.9010 & 1.8000 & 1.101 \\
Maximum Observed & 2.9083 & 1.7948 & 1.114 \\
\hline
\end{tabular}

\end{table}

Each of the four outputs drives a low-impedance load. For a 100~$\Omega$ load, a 5~V TTL high level requires 50~mA, which exceeds the Schmitt trigger's maximum output current of 32~mA. Each output therefore has its own complementary push-pull stage, supplied by $V_{dd}$, built from 2N2222A (NPN) and 2N2907 (PNP) transistors with 1N4148 diodes for base-bias compensation. The signal-conditioning stage thus converts the DDS sine wave at $f_{\mathrm{FTW}}$ into four TTL outputs that are electrically compatible with the ADC and DAC clock inputs of LIGO CDS systems. Section~\ref{sec:measurements} reports their measured frequency, stability, and drift.

\section{Measurements and Performance}
\label{sec:measurements}
We measured the synthesizer output with two counters that use different methods and reach different precision: a purpose-built dual-input reciprocal counter based on an ATmega2560 microcontroller~\cite{ATmega2560Board}, hereafter the ATmega2560 counter, and a Pendulum CNT-91 timer/counter~\cite{PendulumCNT91}. We used them in separate configurations (Figure~\ref{fig:fig_MEGA_and_CNT-91}), so each provides an independent check of the output frequency.

As shown in the connection diagram, the synthesizer and the frequency counters use separate GPS-disciplined 10~MHz references. The ThunderBolt provides the reference for the synthesizer, while the Novus NR3620-OG~\cite{NovusNR3620OG} provides the reference for the frequency counters: it clocks the ATmega2560 counter and serves as the external reference for the CNT-91. With separate references, the measurement characterizes the complete system: the ThunderBolt reference, the DDS, and the signal-conditioning electronics, measured against the NR3620-OG. A measurement with a common reference, described in Section~\ref{sec:common_reference}, isolates the noise added by the synthesizer and the counter. The two GPSDOs are not otherwise linked, but they share a GPS antenna and both steer to the same GPS signals, so their long-term frequencies are correlated by construction. The long-term agreement reported below therefore tests whether the DDS transfers the reference frequency faithfully through the fixed FTW ratio; it is not an independent test of either reference against UTC.

\subsection{Frequency Measurements and Statistical Characterization}
\label{sec:frequency_measurements_and_statistical_characterization}
\begin{figure}[htbp]
   \centering
   \includegraphics[width=0.9\linewidth]
    {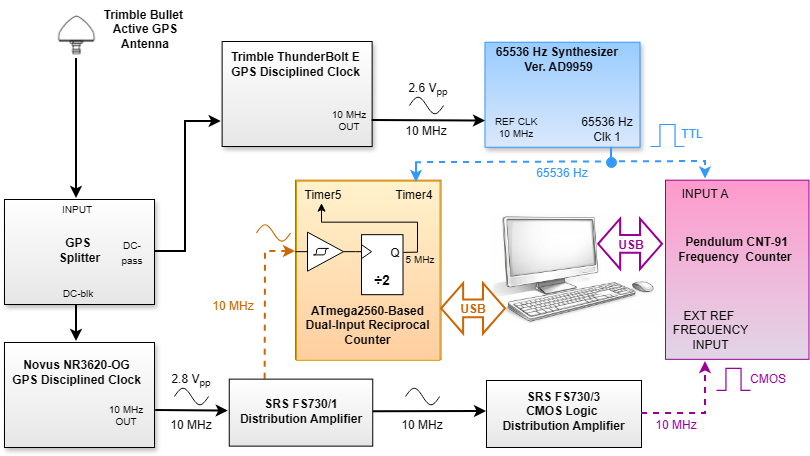}
   \caption{Connection diagrams of the two measurement configurations, which were used separately. Yellow: ATmega2560 dual-input reciprocal counter, with the Novus NR3620-OG 10~MHz reference converted to TTL and divided to 5~MHz. Magenta: Pendulum CNT-91 counter with the Novus NR3620-OG as its external 10~MHz reference. Blue: synthesizer output under test. The synthesizer is referenced to the ThunderBolt~E GPSDO.}
   \label{fig:fig_MEGA_and_CNT-91}
\end{figure}

The ATmega2560 counter provided a preliminary measurement of the output frequency and its offset from 65536~Hz. In Figure~\ref{fig:fig_MEGA_and_CNT-91}, the counter block is shown in yellow. The yellow dashed lines indicate the 10~MHz sinusoidal reference, converted to TTL by a Schmitt trigger and divided by two to provide the 5~MHz timing input to the counter; the blue dashed line indicates the synthesizer output under test. The counter uses two hardware timers: Timer4 counts cycles of the signal under test and defines the gate, and Timer5 counts 5~MHz reference ticks during the gate. Because the number of signal cycles $N_{\mathrm{cycles}}$ is a preset value known to both the firmware and the PC, only $N_{\mathrm{ref\,ticks}}$ is transmitted over USB-UART to the PC, which computes the measured frequency as
\begin{equation}
f_{\mathrm{measured}}=\frac{N_{\mathrm{cycles}}\times f_{\mathrm{ref}}}{N_{\mathrm{ref\,ticks}}},
\end{equation}
\noindent where $N_{\mathrm{cycles}}$ is the preset number of cycles of the signal under test that defines the gate, $f_{\mathrm{ref}}=5$~MHz is the reference frequency, and $N_{\mathrm{ref\,ticks}}$ is the number of reference ticks accumulated during the gate. For a 10~s gate, for example, the counter accumulates approximately $5\times10^{7}$ reference ticks during $N_{\mathrm{cycles}}=655360$ cycles of the synthesizer output.

The counter's resolution is the quantization step $\delta f$, the change in measured frequency that corresponds to one reference tick in $N_{\mathrm{ref\,ticks}}$:
\begin{equation}
\delta f = \frac{f_{\mathrm{measured}}}{f_{\mathrm{ref}} \times t_{\mathrm{gate}}},
\label{eq:eq_MEGA2560_quantization}
\end{equation}
\noindent where $t_{\mathrm{gate}}$ is the gate time. Table~\ref{tab:tab_MEGA2560_quantization} lists $\delta f$ for each gate time.

\begin{table}[h]
\caption{Nominal number of 5~MHz reference ticks $N_{\mathrm{ref\,ticks}}$ and quantization step $\delta f$ of the ATmega2560 counter for each gate time.}

\centering
\begin{tabular}{ccc}
\hline
$t_{\mathrm{gate}}$ & $N_{\mathrm{ref\,ticks}}$ & $\delta f $ \\
(s) & & (mHz)\\
\hline
10 & 50000000 & 1.3107 \\
100 & 500000000 & 0.13107 \\
1000 & 5000000000 & 0.013107 \\
\hline
\end{tabular}
\label{tab:tab_MEGA2560_quantization}
\end{table}

The firmware sets $N_{\mathrm{cycles}}$ to 655360, 6553600, and 65536000 for nominal gate times of 10, 100, and 1000~s. The counter is purpose-built for the synthesizer output rather than designed as a general-purpose instrument; it can be reconfigured for other frequencies by adjusting $N_{\mathrm{cycles}}$ and the reference frequency.

\begin{table}
\centering
\caption{Gaussian fit parameters for the frequency distributions measured with the ATmega2560 counter. The Gaussian mean $\mu$ has statistical uncertainty $\mathrm{err}_{\mu}=\sigma/\sqrt{N}$, where $N$ is the number of measurements within the $\pm3\sigma$ fitting interval; the fitted standard deviation $\sigma$ has uncertainty $\mathrm{err}_{\sigma}=\sigma/\sqrt{2(N-1)}$. The offset of the mean from the expected frequency $f_{\mathrm{FTW}}=65536.005422473$~Hz is $\Delta f=|f_{\mathrm{FTW}}-\mu|$. At every gate time $\sigma$ is smaller than $\delta f$ (Table~\ref{tab:tab_MEGA2560_quantization}), so the fits are poorly constrained (see text).}
\label{tab:tab_MEGA2560_gaussian_parameters}
\begin{tabular}{ccccc}
\hline
$t_{\mathrm{gate}}$ & $\mu \pm \mathrm{err}_{\mu}$ & $\sigma \pm \mathrm{err}_{\sigma}$ & $\Delta f$ & $\Delta f/\mathrm{err}_{\mu}$\\
(s) & (Hz) & (mHz) & ($\mu$Hz) & \\
\hline
10   & 65536.005456 $\pm$ 0.000024 & 0.804 $\pm$ 0.017 & 33.5 & 1.4\\
100  & 65536.0054124 $\pm$ 0.0000025 & 0.0781 $\pm$ 0.0018 & 10.1 & 4.0\\
1000 & 65536.00542049 $\pm$ 0.00000059 & 0.00887 $\pm$ 0.00042 & 1.98 & 3.4\\
\hline
\end{tabular}
\end{table}

\begin{figure}[h!]
\begin{minipage}{0.48\textwidth}
\textbf{(a)} ATmega2560, 10 s
\centering
\noindent\includegraphics[width=\linewidth]{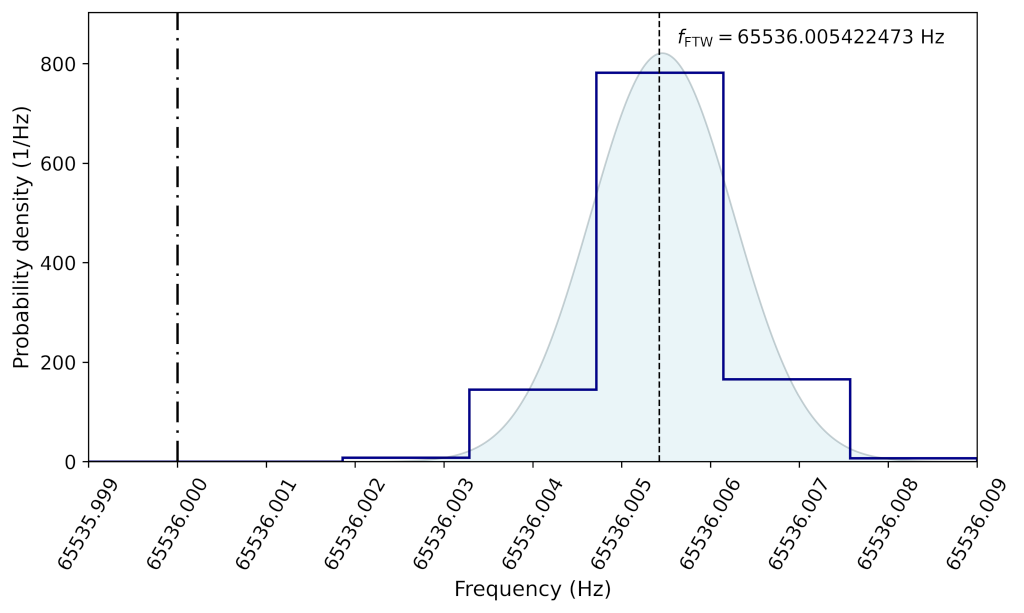}
\end{minipage}
\hfill
\begin{minipage}{0.48\textwidth}
\textbf{(b)} ATmega2560, 100 s
\centering
\includegraphics[width=\linewidth]{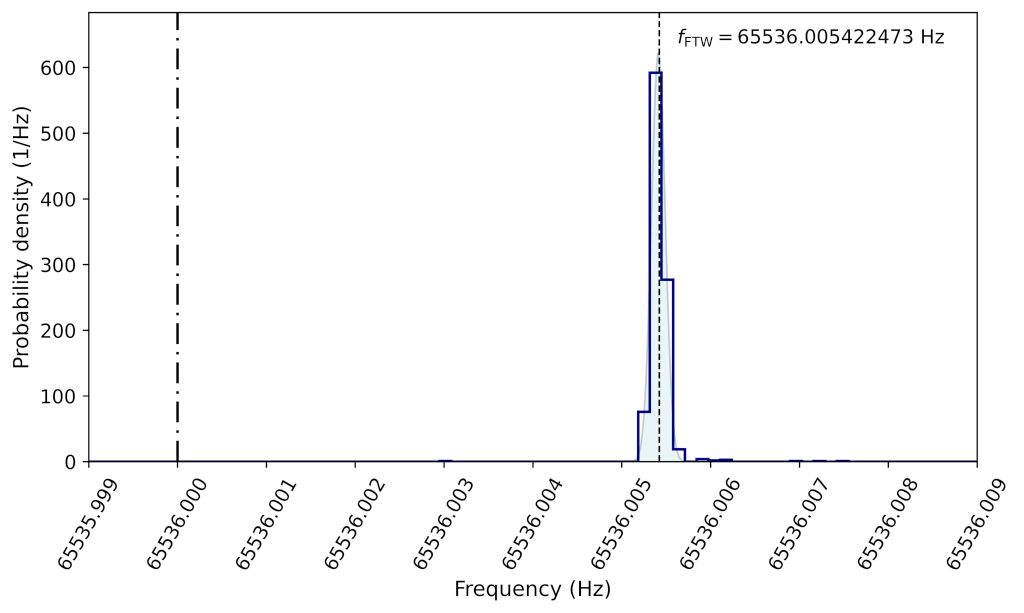}
\end{minipage}
\vspace{0.2cm}
\hspace{-0.1cm}
\begin{minipage}{0.48\textwidth}
\textbf{(c)} ATmega2560, 1000 s
\centering
\includegraphics[width=\linewidth]{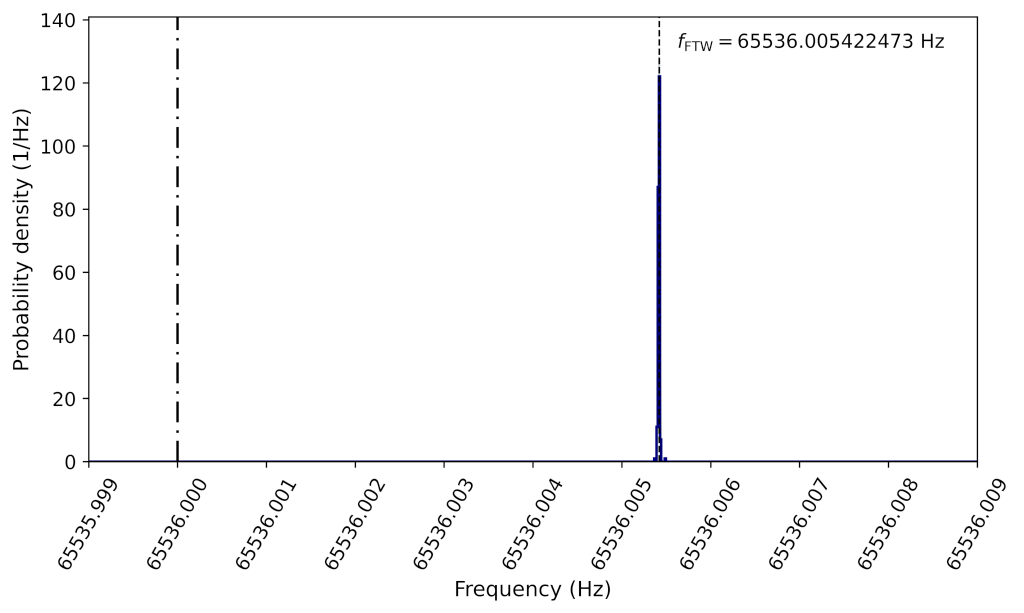}
\end{minipage}
\hspace{0.3cm}
\begin{minipage}{0.477\textwidth}
\textbf{(d)} CNT-91, 10 \-- 1000 s
\centering
\includegraphics[width=\linewidth]{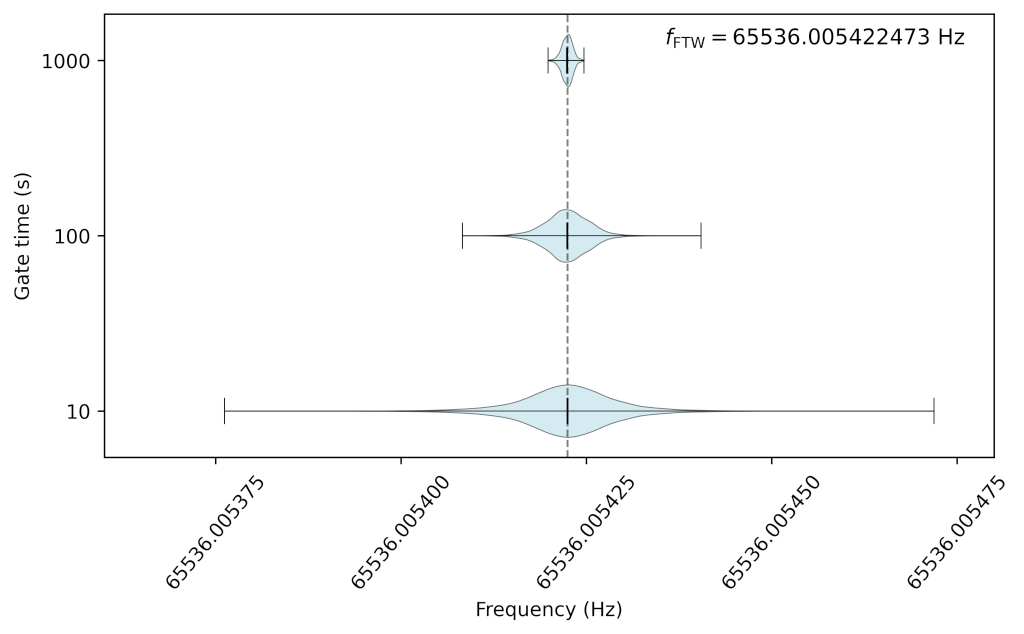}
\end{minipage}
\caption{Frequency distributions of the synthesizer output measured with two independent counters. (a)--(c): ATmega2560 counter at gate times of 10, 100, and 1000~s. Shaded areas show Gaussian fits, and the bin width equals the quantization step $\delta f$ (Eq.~\ref{eq:eq_MEGA2560_quantization} and Table~\ref{tab:tab_MEGA2560_quantization}). Rare outliers beyond the Gaussian distribution, approximately 1\% of all measurements, are attributed to occasional Timer5 overflow counting errors; they are excluded from the fits but shown in the histograms. The dash-dotted vertical line marks the 65536~Hz target. (d): CNT-91 counter at gate times of 10, 100, and 1000~s, shown as violin plots; whiskers mark the minimum and maximum measured values. In all panels, the dashed vertical line marks the expected output frequency $f_{\mathrm{FTW}}=65536.005422473$~Hz for FTW~$=1407375$, offset by $+5.42$~mHz from the target. The CNT-91 distributions narrow as the gate time increases, while their centers remain at $f_{\mathrm{FTW}}$.}
\label{fig:hist_MEGA2560}
\end{figure}

Figure~\ref{fig:hist_MEGA2560}(a)--(c) and Table~\ref{tab:tab_MEGA2560_gaussian_parameters} show the ATmega2560 counter measurements at gate times of 10, 100, and 1000~s (1150, 1003, and 229 samples, respectively). Because the fitted $\sigma$ is only 0.60--0.68 of $\delta f$, the measurements occupy two or three quantization levels. The fitted means, and arithmetic means of the same data, agree with $f_{\mathrm{FTW}}$ to within 0.1~mHz ($1.4\times10^{-9}$ fractional), resolving the 5.42~mHz offset from 65536~Hz. At 100 and 1000~s, both estimators differ from $f_{\mathrm{FTW}}$ by 3--4 standard errors. A frequency offset of the synthesizer or the references would give the same fractional offset at both gate times, whereas the measured offsets fall from $1.5\times10^{-10}$ to $3.0\times10^{-11}$. We attribute these offsets to a systematic error in the ATmega2560 counter; the synthesizer characterization that follows uses the CNT-91.

The CNT-91 counter provided the main measurement: an independent determination of the output frequency and an evaluation of its stability and drift. In Figure~\ref{fig:fig_MEGA_and_CNT-91}, the CNT-91 block and its 10~MHz external reference from the NR3620-OG are shown in magenta, and the synthesizer output under test is shown in blue. The CNT-91 connects to a PC over USB, and custom software sets the gate time and records the measured frequencies. We used the datasets at gate times of 10, 100, and 1000~s for both the frequency analysis and the stability and drift analyses.

Figure~\ref{fig:hist_MEGA2560}(d) shows the CNT-91 frequency distributions for gate times of 10, 100, and 1000~s as violin plots. The spread of the measured frequencies decreases with increasing gate time, as expected when longer averaging reduces the contribution of short-term fluctuations. All three distributions lie within a 120~$\mu$Hz range (65536.00536--65536.00548~Hz) around $f_{\mathrm{FTW}}$. The offsets of their means from $f_{\mathrm{FTW}}$ (0.007--0.053~$\mu$Hz; Table~\ref{tab:tab_CNT-91_statistics}) are far too small to see at this scale and require the quantitative analysis below.

\begin{table}[th]
\centering
\caption{Mean $\mu$ and standard deviation $\sigma$ of the CNT-91 frequency measurements, with uncertainties $\mathrm{err}_{\mu}=\sigma/\sqrt{N}$ and $\mathrm{err}_{\sigma}=\sigma/\sqrt{2(N-1)}$, where $N$ is 41006, 4212, and 444 for the 10, 100, and 1000~s gate times. The offset of the mean from the expected frequency $f_{\mathrm{FTW}}=65536.005422473$~Hz is $\Delta f=|f_{\mathrm{FTW}}-\mu|$.}
\label{tab:tab_CNT-91_statistics}
\begin{tabular}{ccccc}
\hline
$t_{\mathrm{gate}}$ & $\mu \pm \mathrm{err}_{\mu}$ & $\sigma \pm \mathrm{err}_{\sigma}$ & $\Delta f$ & $\Delta f/\mathrm{err}_{\mu}$\\
(s) & (Hz) & (mHz) & ($\mu$Hz) & \\
\hline
10 & 65536.005422466 $\pm$ 0.000000033 & 0.006603 $\pm$ 0.000023 & 0.007 & 0.2 \\
100 & 65536.005422431 $\pm$ 0.000000046 & 0.002996 $\pm$ 0.000033 & 0.042 & 0.9 \\
1000 & 65536.005422420 $\pm$ 0.000000035 & 0.000732 $\pm$ 0.000025 & 0.053 & 1.5 \\
\hline
\end{tabular}
\end{table}
All three CNT-91 means agree with $f_{\mathrm{FTW}}$ within their standard errors: $\Delta f/\mathrm{err}_{\mu}$ is 0.2, 0.9, and 1.5 for the 10, 100, and 1000~s gate times (Table~\ref{tab:tab_CNT-91_statistics}). The largest offset, 0.053~$\mu$Hz at 1000~s, corresponds to a fractional offset of $8.1\times10^{-13}$. The differences between gate times are not statistically significant. The standard error stays nearly constant (0.033--0.046~$\mu$Hz) across gate times because each CNT-91 run lasted a similar 113.9--123.3~hours: the reduction in $\sigma$ at longer gate times is offset by the proportionally smaller number of measurements, so $\sigma/\sqrt{N}$ changes little. These uncertainties assume uncorrelated measurements. The Allan deviation analysis below places the noise between white frequency and white phase modulation; the assumption holds for the former and is conservative for the latter, whose successive frequency measurements are anticorrelated. These statistics test the mean output frequency at each gate time. To test for drift and to measure stability over timescales of hours, we fit a linear model and compute the Allan deviation for each dataset.

\subsection{Frequency Drift Analysis}
\label{sec:frequency_drift_analysis}
Frequency drift refers to a systematic, monotonic change in frequency over the course of the measurement~\cite{IEEE1139_2022}, for example, a slow, continuous increase or decrease in the output frequency over time. We assess drift by fitting the measured frequency to a straight line, $f(t) = f_0 + bt$, where $b$ is the drift rate and $f_0$ is the intercept. Table~\ref{tab:tab_CNT-91_drift_analysis} lists the fitted slope $b$ and its standard error $\mathrm{SE}(b)$ for the 10, 100, and 1000~s datasets; the ratio $b/\mathrm{SE}(b)$ indicates how many standard errors the fitted slope lies from zero~\cite{Bevington2003}. A fitted slope satisfying $|b/\mathrm{SE}(b)| < 2$ (i.e., within two standard errors, or ``2$\sigma$,'' of zero) is consistent with zero at approximately the 95\% confidence level. For all three gate times, $|b/\mathrm{SE}(b)| < 2$ (0.88, 1.16, and 0.24, respectively), indicating no significant frequency drift. The standard errors assume uncorrelated residuals, the same assumption as for the mean frequencies above. A non-zero drift rate $b$ would manifest not only as a slope in the measured frequency time series, but also as an increasing Allan deviation at longer averaging times, since a systematic trend does not average out in the same way as random noise~\cite{Riley2008,Barnes1971}. 

\begin{table}[h]
\centering
\caption{Linear-regression drift rates $b$ and standard errors $\mathrm{SE}(b)$ for the CNT-91 datasets (113.9, 117.0, and 123.3~hours at gate times of 10, 100, and 1000~s). All satisfy $|b/\mathrm{SE}(b)|<2$, consistent with zero drift at approximately the 95\% confidence level.}
\label{tab:tab_CNT-91_drift_analysis}
\begin{tabular}{c c c c}
\hline
$t_{\mathrm{gate}}$ (s) & $b$ (Hz/s) & $\mathrm{SE}(b)$ (Hz/s) & $b/\mathrm{SE}(b)$ \\
\hline
10 & $2.41\times10^{-13}$ & $2.75\times10^{-13}$ & 0.88 \\
100 & $4.40\times10^{-13}$ & $3.80\times10^{-13}$ & 1.16 \\
1000 & $6.46\times10^{-14}$ & $2.71\times10^{-13}$ & 0.24 \\
\hline
\end{tabular}
\end{table}

\subsection{Allan Deviation Analysis}
\label{sec:allan_deviation_analysis}
The Allan deviation~\cite{Riley2008} measures frequency stability as a function of the averaging time $\tau$. Unlike the standard deviation, which describes the overall spread of a dataset, it averages the frequency over consecutive intervals of duration $\tau$ and uses the differences between adjacent averages; smaller differences indicate better stability at that averaging time. It is computed from the fractional frequencies $y_i$ at averaging times $\tau$ that are multiples of the basic measurement interval $\tau_0$:\\

\noindent
\makebox[\textwidth][c]{%
\begin{minipage}{0.45\textwidth}
\begin{equation}
y_i = \frac{f_i-f_{\mathrm{nom}}}{f_{\mathrm{nom}}},
\label{eq:ADEV_fractional_frequency}
\end{equation}
\end{minipage}%
\hspace{0.05\textwidth}%
\begin{minipage}{0.45\textwidth}
\begin{equation}
\tau = m\tau_0,
\label{eq:ADEV_averaging_time}
\end{equation}
\end{minipage}%
}\\

\noindent where $f_i$ is the measured signal frequency, $f_{\text{nom}}=65536$~Hz is the nominal synthesizer frequency, $\tau_0$ is the basic measurement interval corresponding to the CNT-91 gate time, and $m$ is the averaging factor. The synthesizer's true output frequency differs from $f_{\text{nom}}$ by a fixed offset arising from the finite resolution of the FTW. Since Allan variance (see below for non-overlapping and overlapping cases) depends only on differences of $y_i$, this offset cancels exactly and does not affect the reported stability. For a given averaging time $\tau$, the fractional-frequency data are averaged over $m$ consecutive samples.

For the non-overlapping case, consecutive groups of $m$ samples are used to calculate the averaged fractional frequencies, and the averaging intervals do not overlap. Following Eq.~(8) of Ref.~\cite{Riley2008}, the non-overlapping Allan variance is
\begin{equation} 
\sigma_y^2(\tau) = 
\frac{1}{2(M-1)} 
\sum_{i=1}^{M-1} 
\left(y_{i+1}-y_i\right)^2, 
\label{eq:ADEV_non-ovelapping_allan_variance} 
\end{equation}
where $y_i$ represents the fractional frequency averaged over the interval $\tau$, and $M$ is the total number of averaged fractional-frequency values.

For the overlapping case, the averaging interval is shifted by one basic measurement interval $\tau_0$, so that overlapping groups of $m$ samples are used, allowing more frequency differences to be included in the calculation. Following Eq.~(10) of Ref.~\cite{Riley2008}, the overlapping Allan variance is
\begin{equation} 
\sigma_y^2(\tau) = 
\frac{1}{2m^2(M-2m+1)} 
\sum_{j=1}^{M-2m+1} 
\left[ \sum_{i=j}^{j+m-1} 
\left(y_{i+m}-y_i\right) \right]^2,
\label{eq:ADEV_overlapping_allan_variance}
\end{equation}
where $y_i$ represents the fractional-frequency measurement at the sampling interval $\tau_0$, $M$ is the total number of fractional-frequency measurements, and $m$ is the averaging factor.

\noindent In Eqs.~\ref{eq:ADEV_non-ovelapping_allan_variance} and~\ref{eq:ADEV_overlapping_allan_variance}, we follow the notation of Ref.~\cite{Riley2008}; because each $y_i$ comes from a single raw frequency measurement, $M$ equals $N$, the number of raw frequency measurements.

In both cases the Allan deviation is the square root of the Allan variance,
\begin{equation}
\sigma_y(\tau) = \sqrt{\sigma_y^2(\tau)}.
\label{eq:ADEV_allan_deviation}
\end{equation}
We use the overlapping Allan deviation throughout.

\begin{figure}[h!]
   \centering
   \includegraphics[width=0.9\linewidth]%
   {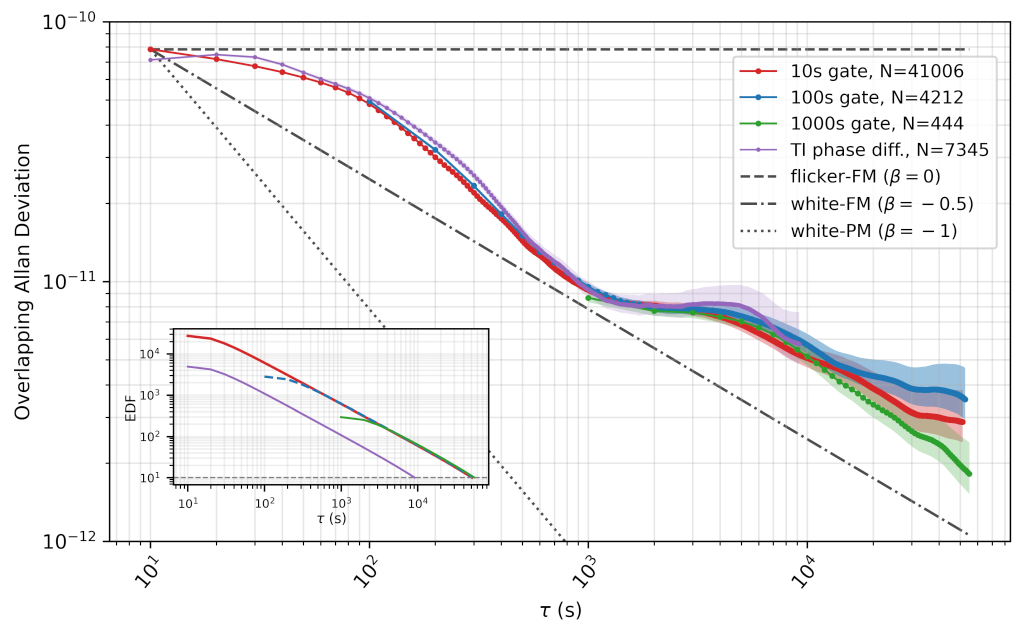}
   \caption{Allan deviation curves for the 10~s, 100~s, and 1000~s gate-time datasets, measured using the \mbox{CNT-91} frequency counter over 113.9~hours ($N = 41006$), 117.0~hours ($N = 4212$), and 123.3~hours ($N = 444$), respectively. The purple curve shows, for comparison, the Allan deviation of the phase difference between the ThunderBolt and NR3620-OG references, obtained from a separate 20.4 h time-interval measurement with the CNT-91 performed after the frequency data collection (10 s sampling step, $N = 7345$). Curves are truncated where the equivalent degrees of freedom (EDF, defined in the text) falls below 10. Shaded regions show the 68\% confidence interval derived from the chi-squared distribution of the equivalent degrees of freedom. Dashed lines indicate the canonical white-FM ($\beta=-0.5$), white-PM ($\beta=-1$), and flicker-FM ($\beta=0$) noise-type slopes, calculated from $\sigma_y^{\mathrm{ref}}(\tau) = \sigma_y(\tau_0) \cdot(\tau/\tau_0)^{\beta_{\mathrm{ref}}}$ with $\tau_0=10$~s, the shortest plotted averaging time, and $\sigma_y(\tau_0)$ taken from the 10~s dataset. Inset: equivalent degrees of freedom as a function of averaging time $\tau$ for each dataset, with a dashed horizontal line marking the EDF~$=10$ truncation threshold.}
   \label{fig:Allan_deviations_10s_100s}
\end{figure}

Each point on an Allan deviation curve carries a statistical uncertainty set by its equivalent degrees of freedom (EDF), the effective number of independent measurements behind it. The EDF is smaller than the number of overlapping windows, because overlapping windows share data, and it depends on the dominant noise type. We use the white-FM approximation of Ref.~\cite{Riley2008} (Section~5.4.1, Table~5),
\begin{equation}
\mathrm{EDF}(N,m) = \left[\frac{3(N-1)}{2m} - \frac{2(N-2)}{N}\right] \cdot \frac{4m^2}{4m^2+5},
\label{eq:EDF_expression}
\end{equation}
where $N$ is the number of frequency measurements and $m=\tau/\tau_0$ is the averaging factor. The noise slopes measured below show that the noise is not purely white FM, so this is a simplifying assumption; it is the common default in frequency-stability analysis~\cite{RileyTechniques2003} and gives a standard, reproducible basis for the calculation.

Following standard practice~\cite{Riley2008} (Section~5.3.2), we report 68\% confidence intervals, constructed from the chi-squared distribution of sample variances (Ref.~\cite{Riley2008}, Eqs.~44--45),
\begin{equation}
\sigma^2_{\mathrm{min}} = s^2 \cdot \frac{\mathrm{EDF}}{\chi^2(p,\mathrm{EDF})},
\qquad
\sigma^2_{\mathrm{max}} = s^2 \cdot \frac{\mathrm{EDF}}{\chi^2(1-p,\mathrm{EDF})},
\end{equation}
where $s$ is the measured Allan deviation and $p=0.84$ for a two-sided 68\% interval. At low EDF the chi-squared distribution is skewed, and the interval becomes strongly asymmetric about $s$. We quantify the asymmetry by the ratio
\begin{equation}
R_A = \frac{\sigma_{\mathrm{max}}/s - 1}{1-\sigma_{\mathrm{min}}/s},
\end{equation}
which equals 1 for a symmetric interval and is approximately 1.99 at $\mathrm{EDF}=10$ and 2.70 at $\mathrm{EDF}=5$. Because $R_A$ grows quickly below $\mathrm{EDF}=10$, we report only points with $\mathrm{EDF}\geq10$. The largest integer averaging factor that meets this threshold,
\begin{equation}
m_{\max} = \max\{\, m : \mathrm{EDF}(N,m) \geq 10 \,\},
\end{equation}
which we find numerically with Brent's method~\cite{Brent1973}, sets the maximum reliable averaging time $\tau_{\max}=m_{\max}\tau_0$: 14.24~hours for the 113.9-hour, 10~s-gate dataset ($N=41006$), 14.61~hours for the 117.0-hour, 100~s-gate dataset ($N=4212$), and 15.28~hours for the 123.3-hour, 1000~s-gate dataset ($N=444$).

Figure~\ref{fig:Allan_deviations_10s_100s} shows the resulting curves. The log-log slope $\beta$ of an Allan deviation curve identifies the dominant noise type~\cite{Riley2008} (Section~5.1, Figure~3a): $\beta=-1$ for white phase modulation (white-PM), $\beta=-0.5$ for white frequency modulation (white-FM), and $\beta=0$ for flicker frequency modulation (flicker-FM). Each curve falls steeply for $\tau\lesssim10^3$~s and flattens at longer $\tau$, where the 10~s and 100~s curves converge. We fit $\beta$ in the short-averaging-time regime, where each curve follows a single power law.

For the 10~s and 100~s datasets, we fit $\beta$ over $\tau = 100$--$1000$~s and obtain $\beta = -0.752 \pm 0.015$ (10~s, $R^2 = 0.998$) and $\beta = -0.742 \pm 0.027$ (100~s, $R^2 = 0.996$), where $R^2$ is the coefficient of determination of the log-log fit. The two slopes differ by 0.3 combined standard errors and are therefore consistent by the same $2\sigma$ criterion used for the drift rates. Both fall between the white-FM ($\beta=-0.5$) and white-PM ($\beta=-1$) slopes.

The synthesizer and the counter use separate GPSDOs. Hence, these curves describe the combined instability of the ThunderBolt, the synthesizer, the counter, and the NR3620-OG reference. At long $\tau$, the relative wander of two GPSDOs, each steering its oscillator to GPS with its own loop dynamics, produces a floor that is independent of gate time; the direct comparison of the two 10\,MHz references described next confirms this.

To establish how much of the measured instability originates from the reference clocks rather than from the synthesizer, the phase (time-interval) difference between the two references used in the experiment, the ThunderBolt driving the synthesizer and the NR3620-OG serving as the external reference of the CNT-91, was measured directly with the CNT-91 in time-interval mode. This was a separate 20.4\,h measurement performed after the frequency data collection. The Allan deviation curve of the phase difference between these two independent GPS-disciplined clocks (Fig.~\ref{fig:Allan_deviations_10s_100s}, purple curve) is $7.1\times10^{-11}$ at $\tau = 10$\,s, $5.1\times10^{-11}$ at 100\,s and $9.3\times10^{-12}$ at 1000\,s, and it reproduces the characteristic shape of the 10, 100 and 1000\,s gate-time Allan deviation curves, including the plateau at about $8\times10^{-12}$ between $10^{3}$ and $5\times10^{3}$\,s. 

\begin{table}[htbp]
\centering
\small
\caption{Comparison of the phase-difference Allan deviation with the Allan deviations measured with 10, 100 and 1000\,s gate times. The curves were compared at their common averaging times between 10 and 9000\,s. Columns: Gate time: gate time of the CNT-91 Allan deviation compared with the phase-difference Allan deviation. Mean difference: mean absolute percent difference of the gate-time Allan deviation from the phase-difference Allan deviation (phase-difference Allan deviation = 100\%). Mean error: mean 68\% confidence interval of the phase-difference Allan deviation, as a percentage of its value, on the side facing the gate-time Allan deviation. Difference/error: mean difference as a percentage of the mean error. Within error: percentage of averaging times at which the difference is within the 68\% confidence interval.}
\label{tab:adev_consistency}
\begin{tabular}{c c c c c}
\hline
$t_{\mathrm{gate}}$ & Mean difference & Mean error & Difference/error & Within error \\
(s) & (\%) & (\%) & (\%) & (\%) \\
\hline
10   & 8.6 & 11.5 & 74.4 & 66.8 \\
100  & 4.4 & 14.7 & 30.2 & 95.6 \\
1000 & 7.4 & 12.0 & 61.8 & 77.8 \\
\hline
\end{tabular}
\end{table}

The agreement was quantified by calculating the percent difference between each gate-time Allan deviation and the phase-difference Allan deviation, taken as 100\%, at the averaging times between 10 and 9000\,s common to the two curves and comparing it with the 68\% confidence interval of the phase-difference Allan deviation (Table~\ref{tab:adev_consistency}). The mean absolute difference between the gate-time Allan deviation and the phase-difference Allan deviation is 8.6\%, 4.4\% and 7.4\% for the 10, 100 and 1000\,s gate times, respectively, smaller than the mean confidence interval of the phase-difference Allan deviation at the same averaging times (11.5\%, 14.7\% and 12.0\%); the mean difference between the two Allan deviations is 74.4\%, 30.2\% and 61.8\% of the mean confidence interval (values below 100\% mean that this difference is smaller than the mean confidence interval), and at most averaging times (66.8--95.6\%) the percent difference between the two Allan deviations falls within the 68\% confidence interval of the phase-difference Allan deviation. The phase-difference Allan deviation is therefore consistent, on average and at most averaging times, with the measured Allan deviations within its uncertainties. Because the phase-difference measurement is shorter and was made in a separate session, the remaining differences can be attributed to its larger statistical uncertainty and to the different measurement periods.

The similarity in shape and magnitude between the phase-difference Allan deviation and the measured 10, 100 and 1000\,s gate-time Allan deviation curves indicates that, assuming the references behaved in the same way during the frequency data collection, the measured stability is limited by the two references. The two-clock measurement places only an upper bound on the synthesizer's instability.

\subsubsection{Common-Reference Measurement}
\label{sec:common_reference}

\begin{figure}[th]
   \centering
   \includegraphics[width=0.9\linewidth]
    {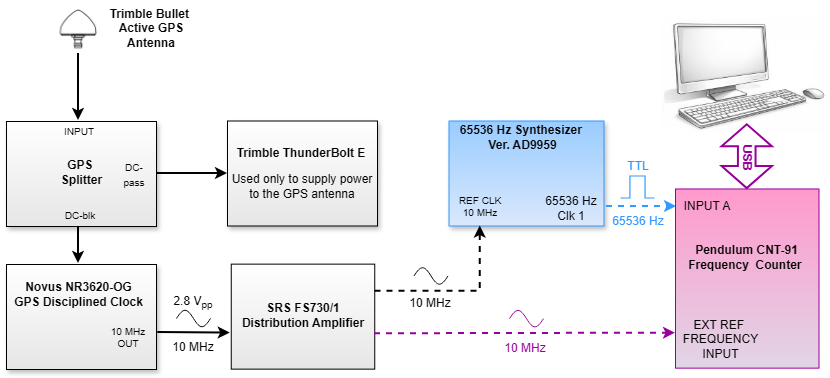}
   \caption{Block diagram of the measurement setup used to isolate the synthesizer's own output stability. The ThunderBolt~E is used only to power the Trimble Bullet active GPS antenna. The Novus NR3620-OG GPS-disciplined clock's 10~MHz is distributed by a SRS~FS730/1 amplifier to the 65536~Hz synthesizer's (AD9959) reference clock input (black dashed) and the Pendulum CNT-91 frequency counter's external reference input (magenta dashed). The measured 65536~Hz TTL (blue) is read by the CNT-91 on Input~A.}
   \label{fig:Synthesizer_and_CNT-91_Novus_synchronized}
\end{figure}

\begin{table}[th]
\centering
\caption{Comparison of the predicted and two-clock Allan deviation at selected averaging times $\tau$ (overlapping Allan deviation, 10~s gate time). Here $\sigma_{\text{synth}}(\tau)$ is the Allan deviation of the synchronized CNT-91 and synthesizer measurement, $\sigma_{\text{TI}}(\tau)$ is the Allan deviation of the time-interval phase-difference measurement, and $\sigma_{\text{two-clock}}(\tau)$ is the two-clock Allan deviation. The prediction assumes that the two noise contributions are independent and add in quadrature, $\text{pred}=\sqrt{\sigma_{\text{synth}}^2+\sigma_{\text{TI}}^2}$. The excess is defined as $(\text{pred}/\sigma_{\text{two-clock}}-1)\times100\%$. The table is limited to $\tau \le 9180$~s, the end of the time-interval record, which is the shortest of the three.}
\label{tab:adev_quadrature}
\begin{tabular}{rccccc}
\hline
$\tau$ (s) & $\sigma_{\text{synth}}(\tau)$ & $\sigma_{\text{TI}}(\tau)$ & $\sigma_{\text{two-clock}}(\tau)$ & pred $=\sqrt{\sigma_{\text{synth}}^2+\sigma_{\text{TI}}^2}$ & excess (\%) \\
\hline
10 & $3.29\times10^{-11}$ & $7.13\times10^{-11}$ & $7.83\times10^{-11}$ & $7.86\times10^{-11}$ & 0.3 \\
20 & $2.31\times10^{-11}$ & $7.47\times10^{-11}$ & $7.18\times10^{-11}$ & $7.82\times10^{-11}$ & 8.9 \\
50 & $1.46\times10^{-11}$ & $6.38\times10^{-11}$ & $6.10\times10^{-11}$ & $6.54\times10^{-11}$ & 7.3 \\
100 & $1.05\times10^{-11}$ & $5.08\times10^{-11}$ & $4.82\times10^{-11}$ & $5.19\times10^{-11}$ & 7.7 \\
200 & $7.42\times10^{-12}$ & $3.43\times10^{-11}$ & $3.01\times10^{-11}$ & $3.51\times10^{-11}$ & 16.6 \\
500 & $4.66\times10^{-12}$ & $1.55\times10^{-11}$ & $1.43\times10^{-11}$ & $1.62\times10^{-11}$ & 13.0 \\
1000 & $3.22\times10^{-12}$ & $9.31\times10^{-12}$ & $9.29\times10^{-12}$ & $9.86\times10^{-12}$ & 6.2 \\
2000 & $2.25\times10^{-12}$ & $8.05\times10^{-12}$ & $8.09\times10^{-12}$ & $8.36\times10^{-12}$ & 3.4 \\
3000 & $1.86\times10^{-12}$ & $8.18\times10^{-12}$ & $7.74\times10^{-12}$ & $8.39\times10^{-12}$ & 8.3 \\
5000 & $1.40\times10^{-12}$ & $8.05\times10^{-12}$ & $6.83\times10^{-12}$ & $8.17\times10^{-12}$ & 19.5 \\
9180 & $1.11\times10^{-12}$ & $5.75\times10^{-12}$ & $5.23\times10^{-12}$ & $5.86\times10^{-12}$ & 12.1 \\
\hline
\end{tabular}
\end{table}

\begin{figure}[th]
   \centering
   \includegraphics[width=0.9\linewidth]
    {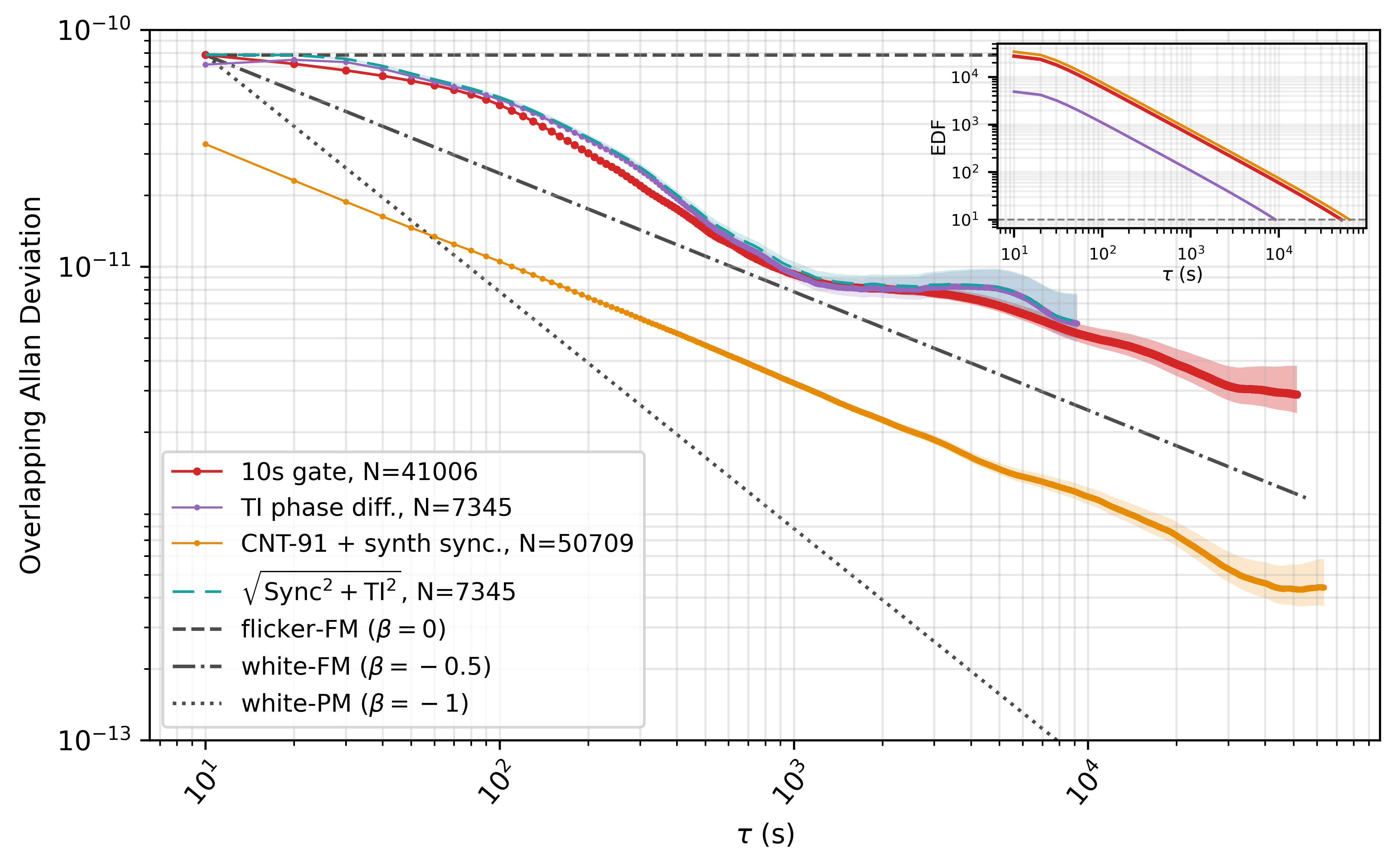} 
    \caption{The Allan deviation curves for the two-clock (10s gate), the CNT-91 and synthesizer synchronized (CNT-91~+~synth sync.), and the time-interval phase-difference (TI phase diff.)\ measurements correspond to $\sigma_{\text{two-clock}}(\tau)$, $\sigma_{\text{synth}}(\tau)$, and $\sigma_{\text{TI}}(\tau)$ in Eq.~\ref{eq:ADEV_quadrature_sum_two-clock}, respectively; the dashed teal curve, $\sqrt{\mathrm{Sync}^2+\mathrm{TI}^2}$, is the corresponding quadrature-sum prediction, $\sqrt{\sigma_{\text{synth}}^2(\tau)+\sigma_{\text{TI}}^2(\tau)}$, i.e.\ the right-hand side of Eq.~\ref{eq:ADEV_quadrature_sum_two-clock}, shown for the $\tau$ values common to both the synchronized and time-interval curves, i.e.\ up to the end of the time-interval record. $N$ is the number of data points in each record. The black dashed, dash-dotted and dotted lines show the slopes of flicker-FM ($\beta=0$), white-FM ($\beta=-0.5$) and white-PM ($\beta=-1$) noise, respectively. The inset shows the equivalent degrees of freedom (EDF) as a function of $\tau$ for each measurement; the horizontal dashed line marks EDF $=10$.}
   \label{fig:ADEV_Synthesizer_and_CNT-91_Novus_synchronized}
\end{figure}

To isolate the synthesizer's own contribution from the reference clocks, we performed an additional measurement, in November 2026, in which both the synthesizer's reference clock and the CNT-91's external reference were supplied by the Novus NR3620-OG GPS-disciplined clock --- the unit already serving as the counter's external reference in the original configuration (Figure~\ref{fig:Synthesizer_and_CNT-91_Novus_synchronized}) --- instead of by two separate disciplined oscillators (Figure~\ref{fig:fig_MEGA_and_CNT-91}). The counter was set to the same frequency measurement default settings as in the two-clock reference measurements from August-September 2026. Because the synthesizer and the counter share a single reference, the reference's own instability is common to both and cancels; the measurement therefore gives the instability added by the synthesizer, together with that of the counter. In this common-reference configuration, the CNT-91 measured the synthesizer's 65536~Hz output in frequency mode with a 10~s gate time over a continuous run of $N=50709$ samples, corresponding to 140.9~h of measurement time, giving a mean frequency of $65536.005422487 \pm 0.000000009$~Hz. The overlapping Allan deviation values are limited to $\tau \lesssim 17.61$ h by the EDF $\geq 10$ criterion (orange curve in Figure~\ref{fig:ADEV_Synthesizer_and_CNT-91_Novus_synchronized}).

To verify that the stability contributions identified above combine consistently, we compared the Allan deviation of the original two-clock configuration, $\sigma_{\text{two-clock}}(\tau)$ (10~s gate, $N=41006$ samples, corresponding to 113.9~h of measurement time), against the quadrature combination of the synthesizer system's own Allan deviation, $\sigma_{\text{synth}}(\tau)$ (140.9~h), and the ThunderBolt--NR3620-OG time-interval phase-difference Allan deviation, $\sigma_{\text{TI}}(\tau)$ (20.4~h), under the assumption that the two contributions are statistically independent:
\begin{equation}
\sigma^2_{\text{two-clock}}(\tau) = \sigma^2_{\text{synth}}(\tau) + \sigma^2_{\text{TI}}(\tau)
\label{eq:ADEV_quadrature_sum_two-clock}
\end{equation}

The quadrature sum reproduces the two-clock Allan deviation to within 0.3--20\% between 10 and 9180~s, and to 0.3\% at 10~s. The sum lies at or above the two-clock curve at every $\tau$. The three measurements come from different sessions: the two-clock run (August–September 2026), the time-interval comparison of the references, and the common-reference run (both November 2026). At 9 of the 11 tabulated averaging times (selected values are given in Table~\ref{tab:adev_quadrature}), $\sigma_{\text{TI}}$ alone exceeds $\sigma_{\text{two-clock}}$, which itself contains the reference contribution, so either the reference pair was less stable during the 20.4~h time-interval session than during the two-clock run, or the time-interval measurement adds noise of its own. We attribute the excess of the sum over the two-clock curve, largest between 20 and 500~s, to this difference between sessions. Within that limitation, the comparison shows that the references account for the two-clock instability, with the synthesizer and counter contributing a factor of 2--6 less.

\subsection{Phase Noise Measurement}

The cross-correlation method~\cite{Riley2008,Fleischmann2015,RubiolaVernotte2010}, a spectral analysis preferred for short $\tau$, was implemented with the synthesizer's configuration of a FTW~$=1407375$, a ThunderBolt reference, and a $100~ \Omega$ load at the output to measure the phase noise of the system. Two phase-locked loops (constructed with independent phase detectors, power supplies, and voltage controlled oscillators), with unity-gain frequencies near 0.9 Hz, held each channel's mixer in quadrature, allowing the mixer outputs to follow the phase fluctuations $ S_\phi(f)$ of the synthesizer. Averaging the cross-spectrum rejects the uncorrelated noise of the two channels and leaves the noise common to both: the noise of the synthesizer, together with any noise coupled into both channels in common, such as mains pickup through shared supplies or grounds~\cite{RubiolaVernotte2010}. A separate single-sideband phase noise measurement also observed the mains pickup at 60~Hz and its odd harmonics. The analysis band (10~Hz--12~kHz) lies above the loop unity-gain frequency and below the 12.9\,kHz low-pass filter, which removes the sum-frequency product at the mixer output.  
\begin{figure}[h!]
   \centering
   \includegraphics[width=0.9\linewidth]
   {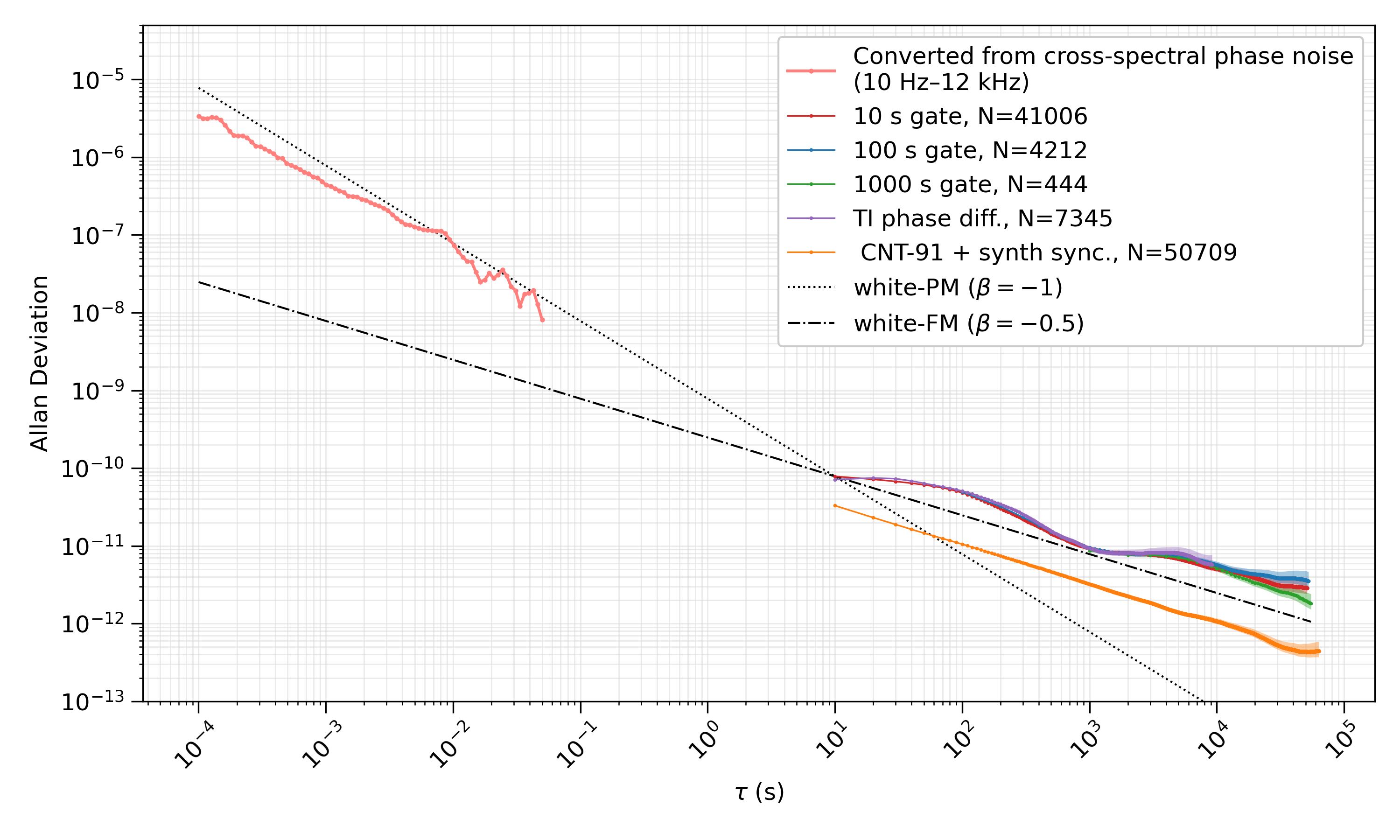}
   \caption{Allan deviation converted from the cross-correlated phase fluctuation spectrum for analysis band of 10~Hz--12~kHz (pink), compared with the overlapping Allan deviations of the two-clock reference, along with common reference measured with the CNT-91  and canonical white-PM and white-FM noise type slope (black dashed lines) calculated the same as in Figure~\ref{fig:Allan_deviations_10s_100s}. The converted curve follows the white phase modulation slope with oscillations from phase modulation of 60\,Hz  mains lines that decay as $1/\tau$.}
   \label{fig:Cross_correlation_Allan_deviation}
\end{figure}
Phase rms jitter $\sigma_{\phi}$ and timing rms jitter $\sigma_{t}$ were obtained by integrating $S_\phi(f)$ from 10~Hz to 12~kHz~\cite{Riley2008} (Section 5.2.19),

\begin{equation} 
\sigma_{t} = \frac{\sigma_{\phi}}{2\pi\nu_0}, \qquad \sigma_{\phi}= \sqrt{\int_{f_L}^{f_H} S_\phi(f)\,\mathrm{d}f}
\end{equation}
where $\nu_0= 65536.0054$~Hz is the carrier frequency and $f_L=10$~Hz and $f_H=12$~kHz are the limits of the analysis band. This yields a timing jitter of 0.38\,ns rms within the analysis band; noise outside the band is not included. Most of this jitter lies in discrete mains lines rather than broadband noise: the 60\,Hz line alone contributes about 40\% of the integrated variance, and the 100\,Hz--1\,kHz band containing its odd harmonics adds a further 23\%. Coherence between the DDS, non-inverting stage with an offset, and synthesizer outputs indicates that the mains lines and the low-frequency noise enter at or before the DDS output. Above about 300\,Hz, where the earlier stages fall below the coherence floor but the TTL output does not, the data indicate that the Schmitt-trigger output stage may add noise to the system. The converted-Allan deviation ~\cite{Riley2008} (Section~6.1 and Sections~7.1-7.2), valid for $f_{H} \gg 1/(2\tau)$~\cite{IEEE1139_2022} where $f_{H}$ is the upper bound of this analysis, falls with a slope of $\beta = -1$ as expected for both white phase noise and discrete phase-modulation lines in Figure \ref{fig:Cross_correlation_Allan_deviation}. Since the analysis band starts at 10~Hz, the converted curve does not reach the averaging times of the counter measurements. Treating the integrated jitter of 0.38~ns as white phase noise gives
\begin{equation}
\sigma_y(10\,\mathrm{s}) = \frac{\sqrt{3}\,\sigma_t}{\tau} \approx 6.6\times10^{-11},
\end{equation}
twice the value of $3.3\times10^{-11}$ measured with a common reference. Two effects could account for the difference. Part of the measured line content may be pickup common to both measurement channels rather than noise on the synthesizer output. In addition, a 10~s gate spans exactly 600 periods of 60~Hz, so for a counter that measures frequency from the start and end of each gate, the mains line and its harmonics cancel.

\subsection{Extended 1000 s Measurement Campaign}
To examine a longer baseline than the runs of Sections~\ref{sec:frequency_drift_analysis} and~\ref{sec:allan_deviation_analysis}, we extended the 1000~s run to 287.2~hours ($N=1034$). Linear regression of this extended dataset finds no significant drift ($b = 2.92\times10^{-14} \pm 8.10\times10^{-14}$~Hz/s, $b/\mathrm{SE}(b)=0.36$), consistent with the shorter-duration results presented in Section~\ref{sec:frequency_drift_analysis}.

\begin{figure}[h!]
\centering
\includegraphics[width=0.9\textwidth]{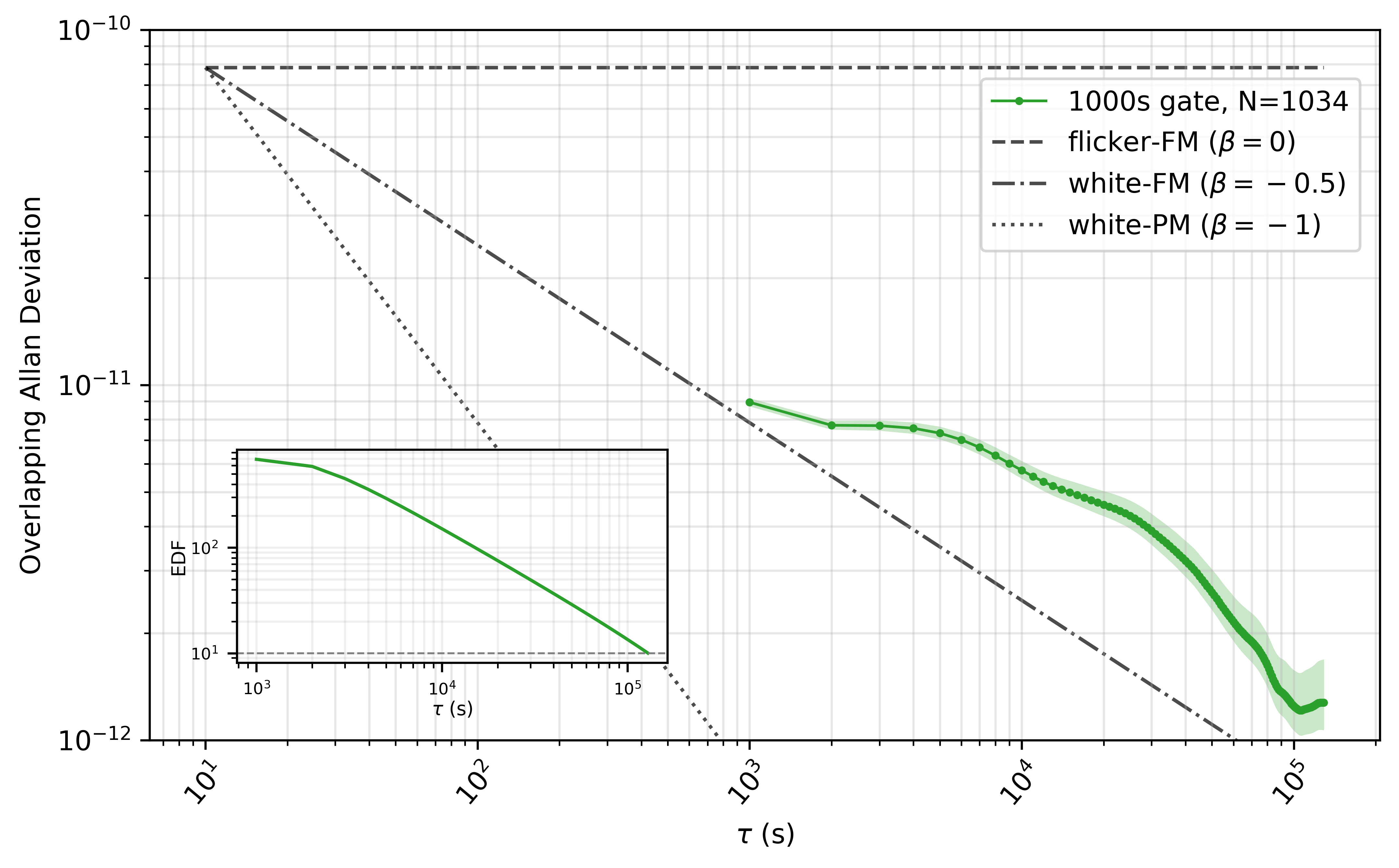}
\caption{Allan deviation of the extended 1000~s gate-time dataset ($N=1034$, 287~hours), measured in two-clock configuration. The shaded region and dashed reference slopes are as in Figure~\ref{fig:Allan_deviations_10s_100s}. The curve is truncated at EDF~$=10$, at $\tau\approx35.8$~hours. The slight upturn in the last few points coincides with the reduced statistical reliability near the EDF threshold and does not show the sustained $\tau^{+1}$ rise expected from linear frequency drift.}
\label{fig:adev_1000s_extended}
\end{figure}

Figure~\ref{fig:adev_1000s_extended} shows the Allan deviation of the extended dataset; the $\mathrm{EDF}\geq10$ threshold limits the reliable range to $\tau\lesssim35.83$~hours. A linear frequency drift $D$, in fractional units per second, adds a component $\sigma_y(\tau)=D\tau/\sqrt{2}$ that rises with slope $+1$~\cite{Riley2008,Barnes1971}. The curve shows a slight upturn only in its last few points, where EDF approaches the threshold, and no sustained rise, consistent with the regression result above.

\section{Conclusions}
\label{sec:conclusions}

We have designed and characterized a DDS synthesizer, referenced to a GPS-disciplined 10~MHz oscillator and configured by a microcontroller, that clocks binary-rate data acquisition systems, tested here as the clock of a LIGO CDS test stand, at $f_{\mathrm{FTW}}=65536.005422473$~Hz, set by $f_{\mathrm{clk}}=200$~MHz, FTW~$=1407375$, and the 32-bit phase accumulator of the AD9959. The output is offset from $2^{16}$~Hz by $+5.42$~mHz ($8.3\times10^{-8}$ fractional) and gains one cycle every 184~s relative to an ideal 65536~Hz clock. 

The synthesizer is intended to clock CDS systems in Syracuse University laboratories for high-power laser systems and optical metrology, including systems driving laboratory digital control loops that do not require data recording, as well as CDS test systems in the Digital Controls Lab supporting the development of a precision timing distribution system. Since the output frequency is programmable, the synthesizer is not limited to 65536 Hz and can be adapted to other binary-rate clock applications in physics data acquisition systems, although the generated frequency may differ from the target by a millihertz-scale offset and does not provide synchronization to the GPS 1 PPS signal. In several earlier tests, the synthesizer operated in stand-alone mode for at least two weeks per test, clocking a CDS test system that digitized function-generator signals on four ADC channels and noise, and recovered automatically after power outages. In separate frequency measurement campaigns, the synthesizer operated continuously for more than 500 hours.

Measured with the CNT-91 counter, the mean output frequency agrees with $f_{\mathrm{FTW}}$ within 1.5 standard errors at gate times of 10, 100, and 1000~s, with offsets of 0.007, 0.042, and 0.053~$\mu$Hz (at most $8.1\times10^{-13}$ fractional). The purpose-built ATmega2560 counter confirms the frequency to within 0.1 mHz; its residual offsets at 100 and 1000 s are attributed to the counter.

Linear regression shows no significant drift: the fitted drift rates are $(2.41\pm2.75)\times10^{-13}$, $(4.40\pm3.80)\times10^{-13}$, and $(0.65\pm2.71)\times10^{-13}$~Hz/s for the 113.9, 117.0, and 123.3-hour runs at gate times of 10, 100, and 1000~s, and $(2.92\pm8.10)\times10^{-14}$~Hz/s for the extended 287-hour run at 1000~s. All are consistent with zero at approximately the 95\% confidence level.

For averaging times of 100--1000~s, the Allan deviation of the measured system falls with a log-log slope between those of white-FM and white-PM noise. Within the statistically reliable range (EDF~$\geq10$), it shows no sustained rise with slope $+1$, the signature of linear frequency drift. Because the synthesizer and counter use separate GPSDOs that share an antenna, these results characterize the complete system against a separate but GPS-correlated reference. A direct comparison of the two GPSDOs reproduces the Allan deviation. With the synthesizer and the counter on a common reference, they add an instability of $3.3\times10^{-11}$ at 10~s, falling to $1.1\times10^{-12}$ at 9180~s, a factor of 2--6 below that of the reference pair.

The fixed-FTW design does not meet the timing requirements of a GPS-synchronized detector data acquisition system, which needs a clock whose long-term mean frequency is exactly $2^{16}$~Hz and whose edges are aligned to the GPS 1~PPS, so that no sample is gained or lost over years of operation. Both requirements can be addressed within the same architecture. The exact tuning word for 65536~Hz at $f_{\mathrm{clk}}=200$~MHz is rational: $\mathrm{FTW}=(65536\times2^{32})/(2\times10^{8})=2^{48}/(2\times10^{8})=2^{48}/(2^{1}\times2^{8}\times5^{8})=2^{39}/390625=1407374.88355328$. Over $5^{8}=390625$ cycles of the 200~MHz clock (1.953125~ms, exactly 128 output periods), the exact word accumulates an integer phase. With 1407374 and 1407375 preloaded in two profile registers, selecting 1407375 for 345138 of every 390625 equal update intervals gives a long-term mean of exactly 65536~Hz for any fixed interval length. The peak phase deviation is set by the 0.047~Hz tuning-word step and the interval length, about 0.7~ns for a 1~ms interval. The result holds only if every interval is counted exactly: one systematic counting error per second at a 1~ms interval would slip about four samples per day. Resetting the DDS phase on the 1~PPS edge would align the output to GPS time, and a continuous measurement of the 1~PPS-to-edge interval, as in the LIGO timing system~\cite{Bartos2010}, would detect and correct counting errors. In the planned detector timing architecture, such a synthesizer would convert the 10~MHz and 1~PPS outputs of a White Rabbit timing node into the 65536~Hz ADC clock. Realizing and characterizing this exact, PPS-aligned version is the next step of this work.

\section{Acknowledgments}
We thank Jameson Rollins for help with setting up LIGO CDS test stands in the Syracuse laboratory and Daniel Sigg for suggesting the investigation of decimal-to-binary sample-rate converters. This work was supported by the National Science Foundation under awards PHY-2409632 and AST-2219109.

\section{Code and Data Availability}
The data analysis framework used in this work consists of three independent Python scripts. The statistical analysis script computes the mean, standard deviation, and Gaussian fit parameters using \texttt{pandas}, \texttt{numpy}, and \texttt{scipy}. The violin plot script is based on \texttt{matplotlib}. The Allan deviation script computes the overlapping and non-overlapping Allan deviation directly, without relying on external statistical libraries; the equivalent degrees of freedom are likewise computed directly, following~\cite{Riley2008} (Table~5), with the corresponding averaging factor found numerically using Brent's method~\cite{Brent1973} (\texttt{scipy.optimize.brentq}). This script also performs the linear regression for the drift analysis and the calculation of the noise slope ($\beta$), both using \texttt{scipy.stats.linregress}, and computes confidence intervals on the Allan deviation estimates using the chi-squared distribution via \texttt{scipy.stats.chi2}. The data and analysis code that support the findings of this study will be made publicly available at
\url{https://github.com/cosmic-explorer/wr-timing}.

\bibliographystyle{JHEP}
\bibliography{biblio}

\end{document}